\documentclass[10pt,twocolumn]{article}
\usepackage[letterpaper,left=0.75in,right=0.75in,top=0.75in,bottom=0.75in]{geometry}
\usepackage{amsmath,amssymb,mathtools,bm,hyperref}
\usepackage{braket}
\usepackage{microtype}
\usepackage{graphicx}
\hypersetup{hidelinks}

\newcommand{\dd}{\mathrm d}
\title{Quantum optics with native excitations of a quantum magnet}
\author{Evgeny Pyshkin$^{1}$, Nikolai Pechuritsa$^{2}$, Yaromir Pizanov$^{1}$,\\
Vladislav Poliakov$^{3}$, and Leonid Levitov$^{3}$\\[0.7em]
{\small $^{1}$ Faculty of Physics, National Research University Higher School of Economics,}\\
{\small Staraya Basmannaya ul. 21/4s1, 105066, Moscow, Russia}\\[0.3em]
{\small $^{2}$ National Research Nuclear University MEPhI}\\
{\small (Moscow Engineering Physics Institute), 115409 Moscow, Russia}\\[0.3em]
{\small $^{3}$ Department of Physics, Massachusetts Institute of Technology,}\\
{\small 77 Massachusetts Avenue, MA02139, USA}}
\date{}
\begin{document}
\twocolumn[
\begin{@twocolumnfalse}
\maketitle
\begin{abstract}
Controlled quantum excitations offer a way to investigate the dynamics of correlated matter. We construct a source of clean, propagating excitations native to a quantum-critical spin chain by driving a local Zeeman defect. In the ideal continuum theory, we show that a linear Zeeman-ramp protocol produces linear superpositions of outgoing Majorana modes propagating to the right and left. These modes represent clean excitations that are minimally entangled with the Majorana sea, namely, they do not leave behind additional particle--hole excitations. The long-range coherence and entanglement of these modes can enable nonclassical quantum-optical probes of spin dynamics. We determine driving protocols suitable for probing long-range entanglement and correlations of spin observables, and illustrate them with the quantum Ising spin chain at criticality.
\end{abstract}
\end{@twocolumnfalse}
\vspace{1em}
]

\begin{figure*}[t]
\centering
\includegraphics[width=0.70\textwidth]{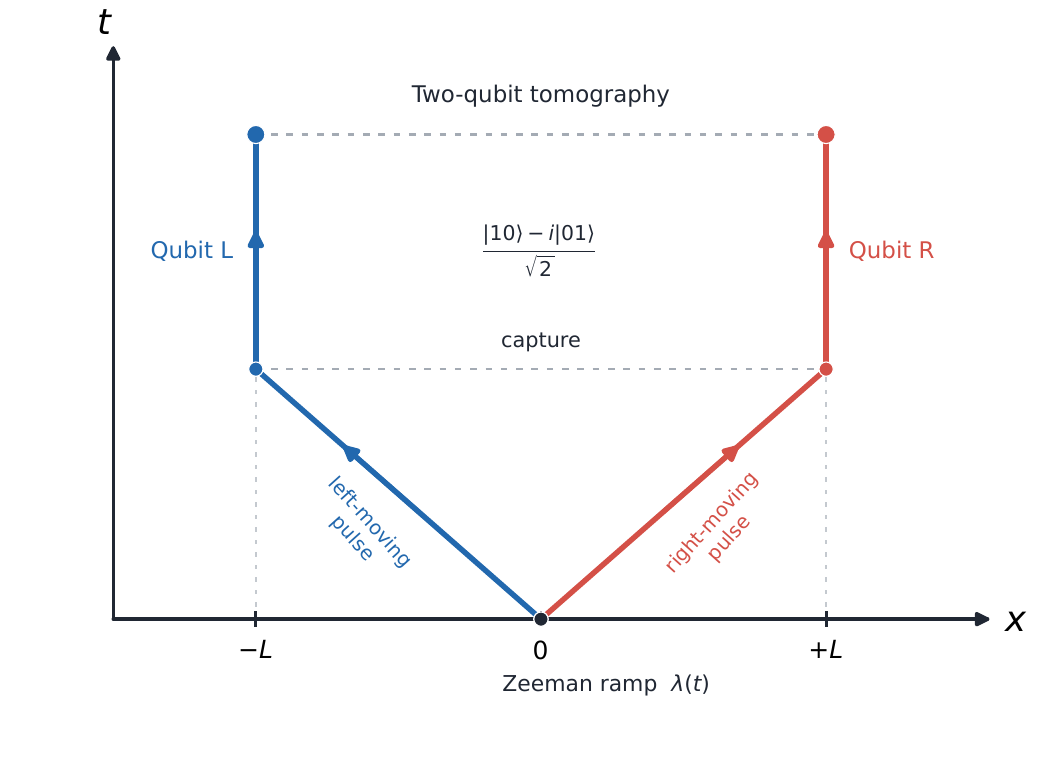}
\caption{Proposed generation and detection of long-range correlations. A local Zeeman ramp $\lambda(t)$ at $x=0$ creates a clean outgoing mode whose right- and left-moving Majorana components propagate toward qubits at $x=+L$ and $x=-L$. The sloping lines indicate wave-packet trajectories. In an ideal coherent capture, the components are transferred to the qubits without revealing which side received the excitation, yielding the displayed state, with the occupation labels ordered right, left. Subsequent two-qubit tomography can reconstruct their coherence and its evolution under coupling to the spin chain. Capture and its parity completion remain proposed steps requiring microscopic treatment.}
\label{fig:majorana-capture}
\end{figure*}

Controlled excitations provide a window into the dynamics of correlated quantum matter. Recent optical experiments use entangled or correlated photon pairs to probe material response and time-resolved dynamics through their joint correlations \cite{DesaiArmitage2026,Ono2013,AlvarezMendoza2025}. In electronic conductors, carefully shaped voltage pulses can create minimal-excitation states whose subsequent propagation reveals the effects of interactions \cite{Dubois2013,Acciai2018,Rech2017}. Can an analogous source be constructed from the native excitations of a quantum spin system? Here we address this question in a critical Ising chain and show, within an ideal continuum theory, how a local Zeeman drive generates clean propagating Majorana modes. Their coherent right--left structure also provides a route to long-range entanglement. Figure~\ref{fig:majorana-capture} illustrates the proposed sequence.

This discussion has its roots in electron optics. Suitable voltage pulses generate minimally entangled pulses (MEPs), also known as levitons, without accompanying particle--hole excitations \cite{LevitovLeeLesovik,Ivanov,Keeling,DuboisTheory,Dubois2013}; experiments have characterized their quantum states and coherent control \cite{Jullien2014,Assouline2023}. Related two-particle interferometry using driven quantum-dot sources has resolved interaction-induced fractionalization of single-electron excitations in quantum Hall edge channels \cite{Freulon2015}. These developments motivate the use of controlled native excitations as probes of many-body dynamics, while leaving open how to generate and detect their counterparts in electrically neutral magnets.

Quantum spin chains provide a setting for this question. Global quenches reveal nonthermal relaxation and the spreading of correlations and entanglement \cite{CalabreseEsslerFagotti,CalabreseCardy}; experiments in trapped-ion chains have observed quasiparticle-mediated entanglement propagation \cite{Jurcevic}. Other phenomena include defect formation during sweeps through a quantum critical point \cite{Dziarmaga,Keesling}, dynamical quantum phase transitions \cite{Heyl}, and confinement of spin excitations \cite{Kormos,Coldea}. Local transverse-field quenches in the critical Ising chain have also been studied exactly \cite{SmacchiaSilva}. Superconducting quantum processors have prepared low-energy Ising states and observed long-range correlations near criticality \cite{Mi2024}, making programmable spin arrays a promising setting in which to investigate pulse generation and propagation.

Here a time-dependent field at one site acts as a scatterer that mixes the critical chain's right- and left-moving Majorana fields. For an ideal linear Zeeman ramp, the scattering phase has a special analytic form: it creates one occupied outgoing mode without an additional quasiparticle excitation cloud. Products of such phases extend the construction to several clean modes, although their corresponding Zeeman fields are more restrictive and may be singular. We use \emph{clean} or \emph{minimal excitation} for the absence of extra excitations; this does not mean that the pulse is spatially unentangled.

We first derive the one-pulse and multipulse solutions and then examine an application to long-range entanglement. Each emitted mode is a coherent right--left superposition; its field correlations can be related to spin observables. Our exact clean-state results concern an ideal zero-temperature, linear-dispersion scattering model. The critical Ising chain is free in its fermionic representation, providing a reference for future studies of interaction effects rather than a calculation of them here. The parity completion of the one-pulse state in a finite chain, its preparation with bounded fields, and its capture by physical detector spins are not solved microscopically here. We therefore distinguish the entanglement of traveling fermionic modes from an operational Bell pair stored in distant spin qubits.

We consider an open spin-$1/2$ chain 
driven by a local time-dependent transverse field,
\begin{equation}
H(t)=-J\sum_j\sigma_j^x\sigma_{j+1}^x-J'\sum_j\sigma_j^z-h(t)\sigma_{j=0}^z.
\label{eq:chain}
\end{equation}
The last term describes Zeeman-ramp control at the site $j=0$, which drives the system dynamics. Below we treat it as a time-dependent defect described by a $2\times2$ scattering matrix for Majorana states. Here $j$ labels lattice sites; $\sigma_j^{x,y,z}$ are Pauli operators, $J>0$ is the nearest-neighbor exchange, $J'>0$ is the uniform transverse Zeeman field, and $h(t)$ is the additional local field. We set the lattice spacing to unity, measure positions in lattice-site units, and take $\hbar=1$ except where stated. Writing the two fields separately makes the approach to criticality and the local nature of the drive explicit.

To identify the propagating degrees of freedom, introduce the Jordan--Wigner string $P_j=\prod_{\ell<j}\sigma_\ell^z$ and lattice Majorana operators
\begin{equation}
\begin{aligned}
a_j&=P_j\sigma_j^x, & b_j&=P_j\sigma_j^y,\\
\sigma_j^z&=-i a_jb_j, & \sigma_j^x\sigma_{j+1}^x&=-i b_j a_{j+1}.
\end{aligned}
\label{eq:jwfirst}
\end{equation}
They are Hermitian and obey $\{a_j,a_k\}=\{b_j,b_k\}=2\delta_{jk}$ and $\{a_j,b_k\}=0$, with $\delta_{jk}$ the Kronecker delta. Equation~\eqref{eq:chain} becomes the quadratic Hamiltonian
\begin{equation}
H(t)=iJ'\sum_j a_jb_j+iJ\sum_j b_j a_{j+1}+ih(t)a_{j=0}b_{j=0}.
\label{eq:JW-H}
\end{equation}
This representation makes time evolution of the fermionic covariance tractable. Away from $j=0$, Bogoliubov quasiparticles have positive energy dispersion
\begin{equation}
E(k)=2\sqrt{J^2+J'^2-2JJ'\cos k}.
\label{eq:dispersion}
\end{equation}
Here $k$ is the wave number. The gap $2|J-J'|$ closes at $J'=J$. At criticality, $E(k)\simeq v|k|$ near $k=0$, where $v=2J$ (or $v=2J/\hbar$ in lattice sites per unit time when $\hbar$ is restored).

Since the Majorana fields are real (Hermitian), the Zeeman-ramp defect can be described by a time-dependent $2\times2$ matrix as follows. The long-wavelength combinations of $a_j$ and $b_j$ become right- and left-moving Hermitian Majorana fields $\xi_R(x),\xi_L(x)$. We normalize them by $\{\xi_\alpha(x),\xi_\beta(y)\}=\delta_{\alpha\beta}\delta(x-y)$, where $\alpha,\beta=R,L$. The continuum Hamiltonian is $H_{\rm cont}(t)=H_{\rm bulk}+H_{\rm imp}(t)$, with 
\begin{align}
& H_{\rm bulk}=-\frac{iv}{2}\int\dd x\,\bigl(\xi_R\partial_x\xi_R-\xi_L\partial_x\xi_L\bigr),\\
& H_{\rm imp}(t)=i\lambda(t)\xi_R(0)\xi_L(0).
\label{eq:continuum-H}
\end{align}
Here $\lambda=\kappa h$ is the defect strength and the matching coefficient $\kappa$ depends on field normalization and short-distance regularization. Away from the defect the two fields obey $(\partial_t+v\partial_x)\xi_R=0$ and $(\partial_t-v\partial_x)\xi_L=0$: the first travels to the right, the second to the left. At the defect the local Zeeman term couples them, allowing an incoming wave to emerge in either direction.

We describe the defect at $j=0$ as a point scatterer with two incoming and two outgoing channels. A right mover approaches from $x<0$, while a left mover approaches from $x>0$; after scattering, the right mover leaves into $x>0$ and the left mover into $x<0$. Explicitly,
\begin{align}
\boldsymbol\xi_{\rm in}(t)&=\sqrt v\begin{pmatrix}\xi_R(0^-,t)\\\xi_L(0^+,t)\end{pmatrix},&
\boldsymbol\xi_{\rm out}(t)&=\sqrt v\begin{pmatrix}\xi_R(0^+,t)\\\xi_L(0^-,t)\end{pmatrix}.
\label{eq:in-out}
\end{align}
The factor $\sqrt v$ converts spatially normalized fields to time-normalized channel fields. Thus the same right-moving field is an incoming channel on the left of the defect and an outgoing channel on its right; similarly, the left-moving field is incoming on the right and outgoing on the left.

To derive the scattering matrix, integrate the equations of motion from Eq.~\eqref{eq:continuum-H} across the defect. In the symmetric point-scatterer prescription, a field at the defect is the average of its two limiting values, $\xi_\alpha(0)=[\xi_\alpha(0^+)+\xi_\alpha(0^-)]/2$. The resulting matching conditions are
\begin{align}
\xi_R^{\rm out}-\xi_R^{\rm in}&=g(t)\bigl(\xi_L^{\rm in}+\xi_L^{\rm out}\bigr),\\
\xi_L^{\rm in}-\xi_L^{\rm out}&=g(t)\bigl(\xi_R^{\rm out}+\xi_R^{\rm in}\bigr),
\label{eq:matching}
\end{align}
where $g(t)=\lambda(t)/(2v)$. All channel fields in these equations are evaluated at the same time $t$. Solving for the outgoing fields yields
\begin{equation}
\begin{aligned}
\boldsymbol\xi_{\rm out}&=S(t)\boldsymbol\xi_{\rm in},\\
S(t)&=\frac{1}{1+g^2}\begin{pmatrix}1-g^2&2g\\-2g&1-g^2\end{pmatrix}\\
&=\begin{pmatrix}\cos\theta&\sin\theta\\-\sin\theta&\cos\theta\end{pmatrix},
\qquad \tan\frac{\theta}{2}=\frac{\lambda}{2v}.
\end{aligned}
\label{eq:S}
\end{equation}
The real rotation angle $\theta(t)$ describes how the drive mixes the channels. For example, an incoming right mover has amplitude $\cos\theta$ to continue to the right and $-\sin\theta$ to leave to the left. The instantaneous scattering relation assumes the low-energy point-defect description and the stated regularization; the microscopic lattice model determines how accurately it applies to a given drive. Defining $\psi=(\xi_R+i\xi_L)/\sqrt2$ diagonalizes this real rotation:
\begin{equation}
\psi_{\rm out}(t)=q(t)\psi_{\rm in}(t),\qquad
q=e^{-i\theta}=\frac{1-i\lambda/(2v)}{1+i\lambda/(2v)}.
\label{eq:q}
\end{equation}
The complex field is a useful combination of two Majorana channels; it does not introduce a conserved microscopic spin-chain charge.

To optimize the driving protocol 
we consider a general time-dependent defect strength $\lambda(t)$ and ask what excitations its scattering matrix $S(t)$ creates. Its energy-space kernel is
\begin{equation}
\mathsf S(E,E')=\int_{-\infty}^{\infty}\frac{\dd t}{2\pi}\,e^{i(E-E')t}S(t),
\label{eq:energy-scattering}
\end{equation}
where $E$ and $E'$ are the outgoing and incoming energies. A static defect conserves energy; a driven defect can mix them. For Majorana excitations, particle--hole symmetry places the positive- and negative-energy branches symmetrically about $E=0$. The block of $\mathsf S$ with $E>0>E'$ therefore mixes positive- and negative-frequency components. In the Bogoliubov description, a nonzero block creates quasiparticle excitations from the incoming vacuum. We assume the same static scattering background before and after the drive; the associated vacuum specifies the initial state, not a separately adjustable Majorana Fermi level.

To make the connection to outgoing modes explicit, introduce annihilation operators $c_\alpha(E)$ for positive-energy quasiparticles in the outgoing right- and left-moving channels, $\alpha=R,L$, normalized by
\begin{equation}
\{c_\alpha(E),c_\beta^\dagger(E')\}=2\pi\delta_{\alpha\beta}\delta(E-E').
\label{eq:energycar}
\end{equation}
Their Hermitian conjugates create the corresponding quasiparticles. The outgoing Majorana field at the source has the expansion
\begin{equation}
\xi_\alpha^{\rm out}(t)=\int_0^\infty\frac{\dd E}{2\pi}\left[c_\alpha(E)e^{-iEt}+c_\alpha^\dagger(E)e^{iEt}\right].
\label{eq:majorana-expansion}
\end{equation}
The full field is Hermitian: its negative-frequency component contains creation operators, while its positive-frequency component contains annihilation operators. Equation~\eqref{eq:energy-scattering} therefore gives the Bogoliubov transformation of these operators. In particular, for $E>0>E'$, $\mathsf S(E,E')$ mixes an incoming creation operator of energy $-E'$ into an outgoing annihilation operator of energy $E$.

We now seek a drive for which this mixing produces \emph{one} clean wave-packet mode. The complex combination $\psi=(\xi_R+i\xi_L)/\sqrt2$ diagonalizes the rotation $S(t)$, reducing the construction to the phase $q(t)$ in Eq.~\eqref{eq:q}. Define the excess scattering amplitude $q_{\rm exc}(t)=q(t)-q_\infty$, where $q_\infty=\lim_{t\to\pm\infty}q(t)$, and its Fourier transform
\begin{equation}
\widetilde q_{\rm exc}(\omega)=\int_{-\infty}^{\infty}\dd t\,e^{i\omega t}q_{\rm exc}(t),\qquad \omega=E-E'.
\label{eq:qexc}
\end{equation}
The subtracted constant produces only elastic scattering and cannot mix positive and negative energies. For the ideal pulses below the integral is understood as an oscillatory integral or with a convergence regulator. A bounded phase analytic in the lower half of the complex-time plane, with the stated asymptotic behavior, has $\widetilde q_{\rm exc}(\omega)=0$ for $\omega<0$. This one-sided spectrum removes the complementary hole-producing crossing in the auxiliary complex-field representation. It does not set the full Majorana mixing block to zero: that block creates the desired outgoing mode.

The simplest nonconstant rational phase with unit modulus on the real axis has one pole at $t_0+i\tau$ and a reflected zero at $t_0-i\tau$, where $t_0\in\mathbb R$ and $\tau>0$. Choosing $q_\infty=-1$ gives
\begin{equation}
q(t)=-\frac{t-t_0+i\tau}{t-t_0-i\tau},\qquad
\lambda(t)=\frac{2v}{\tau}(t-t_0).
\label{eq:q1}
\end{equation}
The second relation follows by substituting $q$ into the inverse of Eq.~\eqref{eq:q}, $\lambda=-2iv(1-q)/(1+q)$: the one-pole solution is generated by a linear Zeeman ramp. The parameters $t_0$ and $\tau$ set its center and temporal width. For this solution,
\begin{equation}
\widetilde q_{\rm exc}(\omega)=4\pi\tau e^{-\tau\omega+i\omega t_0}\Theta(\omega),
\label{eq:qexc1}
\end{equation}
where $\Theta$ is the Heaviside step function.

The resulting positive--negative-energy block of the \emph{full} Majorana scattering matrix is
\begin{equation}
\begin{aligned}
\mathsf S_{+-}(E,E')&=f(E)f(-E')\,\Pi,\qquad E>0>E',\\
f(E)&=\sqrt{2\tau}\,e^{-\tau E+iEt_0},\qquad
\Pi=\frac12\begin{pmatrix}1&i\\-i&1\end{pmatrix}.
\end{aligned}
\label{eq:rank-one}
\end{equation}
The matrix $\Pi$ projects onto one particular superposition of right and left channels. Its normalized eigenvectors are
\begin{equation}
\begin{aligned}
\Pi&=|u\rangle\langle u|,\qquad
|u\rangle=\frac{1}{\sqrt2}\begin{pmatrix}1\\-i\end{pmatrix},\\
\Pi|u_\perp\rangle&=0,\qquad
|u_\perp\rangle=\frac{1}{\sqrt2}\begin{pmatrix}1\\i\end{pmatrix}.
\end{aligned}
\label{eq:channel-projector}
\end{equation}
Thus the energy-mixing block selects the channel vector $|u\rangle$ and the energy profile $f(E)$; its orthogonal channel combination is not excited by this block. To see the occupation of the selected mode, let
\begin{equation}
\begin{aligned}
\mathcal C_{\alpha\beta}(E,E')
&=\frac{1}{2\pi}\bigl\langle c_\beta^\dagger(E')c_\alpha(E)\bigr\rangle\\
&=\bigl[\mathsf S_{+-}\mathsf S_{+-}^\dagger\bigr]_{\alpha\beta}(E,E')\\
&=f(E)f^*(E')\Pi_{\alpha\beta},\quad E,E'>0,
\end{aligned}
\label{eq:pulse-occupation}
\end{equation}
where the expectation value is in the incoming vacuum and the product integrates over the negative incoming energies. Because $\int_0^\infty\dd E\,|f(E)|^2=1$, this positive-energy covariance is a rank-one projector with eigenvalue one on $f(E)|u\rangle$. The ideal drive therefore produces one fully occupied outgoing mode, with all orthogonal positive-energy modes empty. This conclusion uses both the channel projector and the normalized energy profile; a rank-one channel matrix by itself would not establish unit occupation.

We now extend the clean one-pulse solution to 
several multipulse pulses, seeking to create the desired modes without an additional quasiparticle excitation cloud. The construction has two steps: first, find a scattering phase $q(t)$ that produces several clean modes; second, use the relation between $q(t)$ and the local Zeeman field to determine the corresponding driving protocol and examine whether it can be physically implemented. As before, \emph{clean} refers to excitation content, not to the absence of left--right entanglement.

The clean multipulse phases are
\begin{equation}
q_n(t)=e^{i\phi_0}\prod_{a=1}^n\frac{t-t_a+i\tau_a}{t-t_a-i\tau_a}.
\label{eq:blaschke}
\end{equation}
Here $n$ is the number of emitted modes, $t_a$ and $\tau_a>0$ are the center time and width of the $a$th factor, and $\phi_0$ is a constant phase. The construction is analogous to the one-pulse case: each factor is analytic in the lower half-plane, so their product produces no additional holes in the auxiliary complex-field representation. The full Majorana scattering matrix nevertheless mixes positive and negative energies to create the desired modes. Its $n$ distinct poles give $n$ independent separable terms in the energy-mixing kernel, just as the single pole gave Eq.~\eqref{eq:rank-one}. Unitarity makes the corresponding $n$ modes fully occupied. Thus the drive creates $n$ clean modes without an additional excitation cloud.

The wave packets associated with the individual factors span the emitted subspace but need not be orthogonal. For $n=2$, their normalized energy profiles and overlap are
\begin{align}
f_a(E)&=\sqrt{2\tau_a}\,e^{-\tau_a E+iEt_a},\\
|\langle f_1|f_2\rangle|^2&=\frac{4\tau_1\tau_2}{(\tau_1+\tau_2)^2+(t_2-t_1)^2}.
\end{align}
For the general $n$-pulse solution, choose an orthonormal basis $u_a(E)$, $a=1,\ldots,n$, of the emitted wave-packet subspace. Here $n$ counts the pulses, whereas $a$ labels an individual orthogonal packet. As in the one-pulse case, the energy-mixing block factorizes into the rank-one channel projector $\Pi=|u\rangle\langle u|$ and an energy-space kernel. Its singular-value decomposition is
\begin{equation}
\mathsf S_{+-}^{(n)}(E,E')=\left[\sum_{a=1}^{n}u_a(E)v_a^*(-E')\right]\Pi,\qquad E>0>E',
\label{eq:n-pulse-scattering-svd}
\end{equation}
where $v_a$ are orthonormal incoming energy modes and the $n$ nonzero singular values are all one. Thus the full scattering block has rank $n$---in particular, rank two for two pulses---although $\Pi$ still has rank one in the two-dimensional channel space. The outgoing positive-energy covariance generalizes Eq.~\eqref{eq:pulse-occupation} to
\begin{equation}
\mathcal C_{\alpha\beta}^{(n)}(E,E')=
\left[\sum_{a=1}^{n}u_a(E)u_a^*(E')\right]\Pi_{\alpha\beta}.
\label{eq:n-pulse-covariance}
\end{equation}
It describes $n$ fully occupied orthogonal wave packets, each in the same right--left channel superposition $|u\rangle=(1,-i)^T/\sqrt2$.

Define the packet creation operators and the corresponding occupied channel combinations by
\begin{equation}
\begin{aligned}
c_{\alpha,a}^\dagger&=\int_0^\infty\frac{\dd E}{\sqrt{2\pi}}\,u_a(E)c_\alpha^\dagger(E),\\
d_a^\dagger&=\frac{c_{R,a}^\dagger-ic_{L,a}^\dagger}{\sqrt2},
\qquad a=1,\ldots,n.
\end{aligned}
\label{eq:two-packet-operators}
\end{equation}
Let $|\Omega\rangle$ denote the outgoing reference vacuum. The ideal outgoing state is the Slater state $|\Psi_n\rangle=\prod_{a=1}^{n}d_a^\dagger|\Omega\rangle$. As in the one-mode example, odd $n$ requires the appropriate global parity completion in a finite spin chain. For $n=2$ and well-separated factors, the two packet modes are approximately the early and late pulses.

We next ask what field at the source would produce the phase in Eq.~\eqref{eq:blaschke}. The scattering strength $\lambda(t)$ is related to the additional local Zeeman field by $\lambda(t)=\kappa h(t)$. Solving Eq.~\eqref{eq:q} for $\lambda$ gives the inverse relation
\begin{equation}
\lambda_n(t)=-2iv\,\frac{1-q_n(t)}{1+q_n(t)},\qquad h_n(t)=\frac{\lambda_n(t)}{\kappa}.
\label{eq:multi-inverse}
\end{equation}
The first equation tells us how to convert a proposed phase into a continuum defect strength; the second converts that strength into the corresponding local field, once the nonzero matching coefficient $\kappa$ has been determined. Because the inverse relation is nonlinear, the complete product $q_n(t)$ must be inserted before the field is calculated. Although each individual factor can be associated with a linear ramp when used as the one-pulse phase, adding those individual ramps does not, in general, generate their product as a scattering phase.

We note that the finite-time poles of $\lambda_n(t)$, present in multipulse solutions, do not make the ideal scattering phase singular. These poles admit a formal interpretation as rapid switches between large positive and negative local fields. Near a pole at $t=t_i$, write $h(t)=A_i/(t-t_i)+h_{\rm reg}(t)$, where $h_{\rm reg}$ is finite. With a symmetric principal-value prescription, the singular contribution to the accumulated Zeeman phase cancels:
\begin{equation}
\operatorname{PV}\!\int_{t_i-\epsilon}^{t_i+\epsilon}\frac{A_i\,\dd t}{t-t_i}=0.
\label{eq:principal-value-reset}
\end{equation}
The regular part contributes a phase that vanishes with $\epsilon$. Thus, in a symmetric rapid switch, the local spin rotation acquired on one side of the pole is undone on the other. If the switching time $\delta t\ll\hbar/J$, the exchange coupling also has little time to change the spin state, so the switch leaves it unchanged up to corrections that vanish with $\delta t$. This interpretation assumes a symmetric regularization; an asymmetric reset can leave a finite phase. Whether a bounded, finite-bandwidth switch reproduces the ideal continuum scattering state requires a separate microscopic calculation.

For a concrete example, take two factor centers at $t_1=-a$ and $t_2=a$, with half-separation $a>0$, widths $\tau_1,\tau_2>0$, and overall phase $e^{i\phi_0}=-1$. Substituting
\begin{equation}
q_2(t)=-\frac{t+a+i\tau_1}{t+a-i\tau_1}\,
\frac{t-a+i\tau_2}{t-a-i\tau_2}
\label{eq:q2-protocol}
\end{equation}
into Eq.~\eqref{eq:multi-inverse} gives
\begin{equation}
\frac{\lambda_2(t)}{2v}=
\frac{t^2-a^2-\tau_1\tau_2}{(\tau_1+\tau_2)t+a(\tau_2-\tau_1)}.
\label{eq:lambda2-protocol}
\end{equation}
Thus, even though the two factors resemble the one-pulse phase, their combined field is a single nonlinear rational function of time. For equal widths $\tau_1=\tau_2=\tau$, it reduces to $\lambda_2/(2v)=(t^2-a^2-\tau^2)/(2\tau t)$, which has a pole at $t=0$.

This pole exposes a limitation of the ideal protocol. The phase $q_2(t)$ itself remains finite and smooth there, but the inverse relation requires an infinite $\lambda_2$ when $q_2=-1$. More generally, for $n>1$ based at $q(\pm\infty)=-1$, the extra windings generally require interior passages through $q=-1$. The resulting ideal phases are therefore exact clean solutions of the continuum \emph{scattering} problem, but their inverse fields need not be realizable by a bounded Zeeman drive.

In fact, a bounded continuous drive that returns to the same finite value traces a contractible arc of the phase circle and has zero winding and zero net spectral flow in the ideal infinite-band scattering model. It cannot globally reproduce a pure nonzero-winding output without compensating excitations. A practical approximation must specify a finite detection window, compensating modes, a different reference sector, or ultraviolet physics; its full excitation content must be quantified.

The clean-pulse construction also produces a vehicle for probing correlations between distant parts of the chain. The one-mode solution gives the simplest illustration: its occupied channel is a coherent superposition of a right mover and a left mover. We first describe this ideal mode state and then relate its correlation functions to spin observables.

For the one-pulse solution, the function $f$ defines the outgoing right- and left-moving packet operators $c_\alpha^\dagger$, distinguished from the energy-resolved operators $c_\alpha^\dagger(E)$ by the absence of an energy argument,
\begin{equation}
c_\alpha^\dagger=\int_0^\infty\frac{\dd E}{\sqrt{2\pi}}\,f(E)c_\alpha^\dagger(E),\qquad \alpha=R,L.
\label{eq:wavepacket}
\end{equation}
Combining these two packet operators with the components of $|u\rangle$ creates the occupied mode selected by Eq.~\eqref{eq:pulse-occupation}. Thus, if $\ket\Omega$ denotes the vacuum of the outgoing reference modes, the formal one-mode state is
\begin{equation}
d^\dagger\ket\Omega=\frac{c_R^\dagger-ic_L^\dagger}{\sqrt2}\ket\Omega.
\label{eq:onebell}
\end{equation}
To see the entanglement explicitly, use $|n_Rn_L\rangle$ for the occupations $n_R,n_L\in\{0,1\}$ of the two emitted packet modes. Equation~\eqref{eq:onebell} becomes
\begin{equation}
|\Psi\rangle=\frac{|10\rangle_{RL}-i|01\rangle_{RL}}{\sqrt2}.
\label{eq:onebell-occupation}
\end{equation}
The excitation is not assigned to one direction: the two alternatives form a coherent superposition. In particular, $\langle c_R^\dagger c_L\rangle=-i/2$ in this phase convention. If the left packet mode is traced out, the state of the right packet mode is instead
\begin{equation}
\rho_R^{(1)}=\frac12|0\rangle\langle0|+\frac12|1\rangle\langle1|,
\qquad S(\rho_R^{(1)})=\ln2.
\label{eq:onebell-reduced}
\end{equation}
Thus an observer with access to only the right packet finds it occupied with probability $1/2$; the phase coherence resides in correlations between the two sides. The entropy $S$ quantifies the right--left entanglement of this \emph{ideal fermionic mode state}. It is not, by itself, a measurement of entanglement between spatially localized spin qubits: the Jordan--Wigner strings and the capture process must be accounted for.

There is an additional parity constraint. Equation~\eqref{eq:onebell} has odd total quasiparticle parity, so a parity-preserving drive on an isolated finite chain cannot generate this state \emph{alone} from an even-parity initial state. A source, boundary, zero mode, ultraviolet sector, or a different parity sector must complete the description; local parity constraints also affect access to the coherence. A microscopic source-and-detector construction resolving the one-pulse parity completion is outside the scope of the present work.

In the free, linear continuum theory the wave packets propagate ballistically: their normalized mode coherence does not decay merely because the two components separate. Capturing this coherence in local spin qubits is a further task. A detector interaction can leave information in residual chain modes, create extra excitations, or be constrained by parity. Calculating the resulting fidelity requires a specified source, detector Hamiltonian, and switching protocol; it is not determined by the ideal scattering state alone.

For incoming ground-state fields, use $G_0(s)=1/[2\pi i(s-i0^+)]$. At position $x$ and observation time $T$, the outgoing field samples the source at the retarded time $u=T-|x|/v$. The outgoing correlator at retarded times $u,u'$ is
\begin{equation}
\begin{aligned}
G^{\rm out}(u,u')=G_0(u-u')
\begin{pmatrix}\cos\Delta\theta&\sin\Delta\theta\\-\sin\Delta\theta&\cos\Delta\theta\end{pmatrix},\\
\Delta\theta=\theta(u)-\theta(u').
\end{aligned}
\label{eq:Gout}
\end{equation}
Subtracting the static reference changes the diagonal entries to $G_0(\cos\Delta\theta-1)$ and leaves the off-diagonal entries unchanged. The point-split, equal-retarded-time cross signal is
\begin{equation}
i\Delta G_{RL}(u,u)=\frac{\dot\theta(u)}{2\pi}=\frac{1}{\pi}\frac{\tau}{(u-t_0)^2+\tau^2},
\end{equation}
where the final expression is for the one-pulse solution. It remains unchanged as two detectors follow opposite rays to larger distances. This dimensionful field correlator is not, by itself, a Bell witness.

To see how the propagating coherence appears in physical spin variables, return to the Jordan--Wigner operators in Eq.~\eqref{eq:jwfirst}. For two lattice sites $j<k$,
\begin{equation}
-i\langle b_ja_k\rangle=\left\langle\sigma_j^x\left(\prod_{j<\ell<k}\sigma_\ell^z\right)\sigma_k^x\right\rangle.
\end{equation}
A Majorana two-point function is a spin \emph{string} correlator. A chiral projection requires lattice-to-continuum matching; local $xx$ and $xy$ correlations generally involve Pfaffians, not a single Majorana correlator.

A local transverse spin contains both chiralities, $\sigma^z-\langle\sigma^z\rangle_{\rm bulk}\simeq\mathcal A\,\varepsilon$ with $\varepsilon=i(\sqrt v\,\xi_R)(\sqrt v\,\xi_L)$ expressed using time-normalized fields. The nonuniversal coefficient $\mathcal A$ absorbs this choice of field normalization. Retaining the incoming field at each detector gives, for $x=X>0$, $y=-Y<0$, and $u=T-X/v$, $u'=T-Y/v$,
\begin{equation}
\Delta\langle\varepsilon(X,T)\varepsilon(-Y,T)\rangle_c=
\frac{v^2[\cos\theta(u)\cos\theta(u')-1]}{4\pi^2(X+Y)^2}.
\label{eq:zz}
\end{equation}
Here the reference has $q_\infty=-1$, and the continuum normalization is absorbed into $\mathcal A$. For $X=Y$ and fixed $u$ the local $zz$ excess decays as $-\sin^2\theta(u)/(2X)^2$. This differs from the distance-independent outgoing-mode coherence because a local spin also contains a counterpropagating incoming field. Spin correlators alone do not establish a Bell pair.

We now outline how two detector qubits could capture the counterpropagating components and probe spin dynamics through their subsequent loss of coherence. The detectors sit near chain sites $x_R=+L$ and $x_L=-L$, separated by $2L$. Their Pauli matrices are denoted by $X_s^D,Y_s^D,Z_s^D$, with $s=R,L$, to distinguish them from the chain spins $\sigma_j^{x,y,z}$. A related two-qubit noise-spectroscopy method has been demonstrated with superconducting qubits coupled to an engineered environment \cite{vonLupke2020}.

First consider ideal, coherent capture of the one-pulse state in Eq.~\eqref{eq:onebell-occupation}. The two detectors start in $|00\rangle_D$ and absorb the right- and left-moving wave-packet modes without revealing which detector captured the excitation. If the residual chain and source degrees of freedom are left in the same state $|B\rangle$ for the two alternatives, the target mapping is
\begin{equation}
\frac{c_R^\dagger-ic_L^\dagger}{\sqrt2}|\Omega\rangle|00\rangle_D
\;\longmapsto\;
|B\rangle\,\frac{|10\rangle_D-i|01\rangle_D}{\sqrt2}.
\label{eq:capture-target}
\end{equation}
The first and second detector entries label $R$ and $L$. Equation~\eqref{eq:capture-target} specifies a desired mode-to-qubit transfer, not a demonstrated local spin interaction. A physical capture protocol must obey the global parity constraint discussed above, including any source, boundary or other degrees of freedom that complete it. Imperfect capture can leave different residual chain states for the two alternatives and thus reduce their detector coherence.

After capture, we model the simplest subsequent dynamics by a controllable longitudinal coupling to the local transverse chain spins,
\begin{equation}
\begin{aligned}
H_{\rm probe}(t)=\frac12\sum_{s=R,L}g_s(t)Z_s^D\,\delta\sigma^z(x_s,t),
\\
\delta\sigma^z=\sigma^z-\langle\sigma^z\rangle_B.
\end{aligned}
\label{eq:detector-coupling}
\end{equation}
Here $g_s(t)$ is the coupling envelope and $\langle\cdot\rangle_B$ is an expectation value in a specified chain state. The mean spin produces a deterministic detector phase that can be calibrated. This coupling commutes with each $Z_s^D$ and hence causes pure dephasing in the detector computational basis; it cannot itself capture the pulse. For the ideal target state, the relevant coherence is $c_\Psi=\langle 01|\rho_D|10\rangle$, initially $-i/2$. Its real and imaginary parts follow from two-qubit tomography,
\begin{equation}
c_\Psi=\frac{\langle X_R^DX_L^D+Y_R^DY_L^D\rangle
+i\langle X_R^DY_L^D-Y_R^DX_L^D\rangle}{4}.
\label{eq:detector-tomography}
\end{equation}
A change in its magnitude measures loss of coherence between the two capture alternatives, while its phase records their relative phase. For an initially ideal target state with pure dephasing and no leakage, the Bell fidelity optimized over a known phase is $F_\Psi=[1+2|c_\Psi|]/2$. More general imperfections require the full tomographic density matrix.

To obtain an analytic benchmark, independently prepare a detector Bell state and an equilibrium chain in a product state at the start of the probing interval. This assumption is \emph{not} a consequence of capture; its limitations are discussed below. Let the chain be stationary, and define its symmetrized spectrum
\begin{equation}
S_{ss'}(\omega)=\int_{-\infty}^{\infty}\!dt\,e^{i\omega t}
\frac12\left\langle\left\{\delta\sigma^z(x_s,t),\delta\sigma^z(x_{s'},0)\right\}\right\rangle_B.
\label{eq:detector-spectrum}
\end{equation}
We choose identical couplings $g_R=g_L=g$ during $0<t<T$, and zero otherwise. The $|01\rangle_D$ and $|10\rangle_D$ alternatives couple to the \emph{difference} of the fluctuations at the two sites. By contrast, the coherence of a separately prepared state $(|00\rangle_D+|11\rangle_D)/\sqrt2$ couples to their sum. To second order in $g$, their magnitudes take the form $|c_\Psi(T)|=e^{-\chi_-}/2$ and $|c_\Phi(T)|=e^{-\chi_+}/2$, respectively. Comparing the two therefore isolates a filtered cross-correlation; preparing the second state requires additional detector control and, where relevant, a parity reference.

For a homogeneous infinite critical chain at zero temperature, Eq.~\eqref{eq:detector-spectrum} can be evaluated by Wick contraction. In the field normalization of Eq.~\eqref{eq:continuum-H}, write $\delta\sigma^z\simeq\mathcal B\,i\xi_R\xi_L$, where $\mathcal B=v\mathcal A$ with the matching coefficient $\mathcal A$ defined above. With an illustrative ultraviolet frequency cutoff $\Lambda$, the local and cross-spectra are
\begin{align}
S_{RR}(\omega)=S_{LL}(\omega)
&=\frac{\mathcal B^2|\omega|}{4\pi v^2}e^{-|\omega|/\Lambda},\\
S_{RL}(\omega)
&=S_{RR}(\omega)\,\operatorname{sinc}\!\left(\frac{2L|\omega|}{v}\right),
\label{eq:detector-cross-spectrum}
\end{align}
where $\operatorname{sinc}z=\sin z/z$ and $\operatorname{sinc}0=1$. The distance-dependent factor carries the flight time $2L/v$ between the two detector positions. The cutoff describes the limits of the continuum approximation; the microscopic lattice fixes the high-frequency response.

Substituting these spectra into the weak-coupling dephasing formula gives
\begin{equation}
\begin{aligned}
\chi_\pm(T,L)=\frac{g^2\mathcal B^2}{2\pi^2v^2}
\int_0^\infty\frac{d\omega}{\omega}\,e^{-\omega/\Lambda}
&[1-\cos(\omega T)]\\[-2pt]
&\times
\left[1\pm\operatorname{sinc}\!\left(\frac{2L\omega}{v}\right)\right].
\end{aligned}
\label{eq:detector-dephasing}
\end{equation}
The difference $\chi_+-\chi_-$ is set by the cross-spectrum. When the two detectors experience identical fluctuations, the difference-sensitive $\Psi$ coherence is protected against that common fluctuation; at large separations the cross contribution becomes small for a fixed observation time. Changing $T$, $L$, or the coupling envelopes varies the frequency filter and can reveal the spatial and temporal dependence of the chain correlations. The spin bilinear in Eq.~\eqref{eq:detector-spectrum} is not a Gaussian bath variable: Eq.~\eqref{eq:detector-dephasing} retains the second cumulant and is a weak-coupling result, not an exact exponential decay law. Correlations alone are not an entanglement witness for the chain.

The equilibrium calculation is a reference measurement, not yet the prediction for actual capture. In general, the source drive creates a nonstationary chain state and the capture interaction correlates it with the detectors. If $a,b$ label detector configurations, the exact conditional pure-dephasing evolution is
\begin{equation}
\begin{aligned}
\rho_{ab}^D(T)=e^{-i(E_a-E_b)T}\,\operatorname{Tr}_B
\left[U_a(T)\rho^B_{ab}(0)U_b^\dagger(T)\right],\\
\rho^B_{ab}(0)=\langle a|\rho_{DB}(0)|b\rangle,
\end{aligned}
\label{eq:detector-conditional}
\end{equation}
where $E_a$ is the detector energy, $U_a$ is the chain evolution conditioned on $a$, and $\rho_{DB}(0)$ is the joint state left by capture. Only when the detector and chain are initially uncorrelated does $\rho^B_{ab}(0)=\rho^D_{ab}(0)\rho_B$. A microscopic capture-and-probe calculation is needed to determine these conditional states and the detector fidelity. In Appendix~\ref{app:pulse-tomography} we calculate a pulse-dependent source-on/source-off signal for two independently prepared qubits weakly sampling the chain as the pulse passes. Their joint tomography isolates a filtered, nonstationary spin cross-correlation and gives a distinct pulse-shaped signal in the ideal continuum theory. This weak-sampling calculation does not include pulse capture: the equilibrium formulas above cannot be applied to the post-capture state without the additional analysis in Eq.~\eqref{eq:detector-conditional}.

In summary, 
a time-dependent Zeeman defect provides a continuum-theory construction of clean Majorana pulses in a critical spin chain. A linear ramp produces one occupied outgoing mode, and products of scattering phases generate a finite set of occupied modes without an additional quasiparticle excitation cloud. The full Majorana scattering matrix mixes positive and negative energies to create these modes; minimal excitation refers to the absence of \emph{additional} excitations, not to the absence of this mixing.

Each occupied mode combines right- and left-moving components. For one pulse, their coherent superposition gives a long-range entangled fermionic mode state, with signatures in outgoing field and spin-string correlations. These correlations do not alone demonstrate a Bell pair of physical spin qubits. Establishing such a resource requires a finite-chain account of source parity and a parity-compatible capture protocol, including detector backaction and residual coupling to the continuum. If captured with adequate fidelity, remote entangled ancillas could be used for nonlocal stabilizer measurements in distributed error correction \cite{distributed}; a working protocol also requires local gates, heralding, communication and a decoder.

The multipulse solutions also invite the study of time-bin encodings and their entanglement. Their detailed preparation, coherent capture and applications are left for future work. Another priority is to quantify how bounded finite-bandwidth drives approximate the ideal scattering states, including all compensating excitations and the effects of finite temperature and dispersion. 

More broadly, our results suggest a direction for quantum optics in quantum matter: using entangled native quasiparticle modes as probes of the medium that supports them. The Zeeman-ramp protocol provides an ideal source of clean, fully coherent right--left superpositions without an accompanying cloud of unwanted quasiparticle excitations. If these correlations can be transferred to distant qubits, controllable qubit--chain coupling and two-qubit tomography could turn their subsequent dynamics into a probe of coherence and spatial correlations in the Majorana liquid. The proposed capture and detection remain to be established microscopically, but together they offer a route from an exactly solvable source to quantum-optical measurements of the dynamics and entanglement of a quantum-critical magnet.

\noindent\textbf{Acknowledgments.} We thank Peter Armitage, Eugene Demler, Charles Marcus and Yuri Lensky for useful discussions.

\appendix
\section{Pulse-dependent signal in two-qubit tomography}
\label{app:pulse-tomography}
We show how to extract a source-induced spin correlation using two qubits that weakly sample the passing pulse. This is a separate protocol from the ideal capture in Eq.~\eqref{eq:capture-target}: the qubits are prepared independently of the chain, and the weak longitudinal coupling does not absorb the excitation. It provides a pulse-dependent benchmark without assuming a Bell state has been captured or that the post-capture chain is in equilibrium.

Prepare each qubit in $|+\rangle=(|0\rangle+|1\rangle)/\sqrt2$, so that $\rho_D(0)=|++\rangle\langle++|$. The detectors remain decoupled while the source prepares the driven chain. In a matched reference experiment the source has the static scattering phase $q_\infty=-1$ used in Eq.~\eqref{eq:zz}; on a lattice this ideal reference and the unbounded ramp require a separate finite-bandwidth implementation. The same initial detector state, control sequence, and readout are used in the source-on and reference experiments. In each, switch on the coupling in Eq.~\eqref{eq:detector-coupling} through short windows near times $T_R,T_L$, then perform two-qubit tomography.

The two detector coherences can be obtained in the \emph{same} tomographic measurement. In addition to $c_\Psi=\rho^D_{01,10}$ in Eq.~\eqref{eq:detector-tomography}, define $c_\Phi=\rho^D_{00,11}$, measured as
\begin{equation}
c_\Phi=\frac{\langle X_R^DX_L^D-Y_R^DY_L^D\rangle
-i\langle X_R^DY_L^D+Y_R^DX_L^D\rangle}{4}.
\label{eq:pulse-tomography-phi}
\end{equation}
Both coherences initially equal $1/4$. For each source setting $a=\mathrm{on},\mathrm{off}$, define the contrast losses
\begin{equation}
\begin{aligned}
\chi_-^{(a)}&=-\ln\!\frac{|c_\Psi^{(a)}|}{|c_\Psi(0)|},\qquad
\chi_+^{(a)}=-\ln\!\frac{|c_\Phi^{(a)}|}{|c_\Phi(0)|},\\
\Delta\chi_\pm&=\chi_\pm^{(\mathrm{on})}-\chi_\pm^{(\mathrm{off})}.
\end{aligned}
\label{eq:pulse-contrast-loss}
\end{equation}
The logarithms compare the magnitudes of the coherences before and after the sensing windows; known detector phases can be calibrated separately. The two combinations respond to the sum and difference of the chain fluctuations, respectively.

For a driven chain the correlations need not be stationary. Define the symmetrized, connected correlation
\begin{equation}
\begin{aligned}
C_{ss'}^{(a)}(t,t')=\frac12\bigl\langle\{\delta\sigma^z(x_s,t),\delta\sigma^z(x_{s'},t')\}\bigr\rangle_a,
\\
\Delta C_{RL}=C_{RL}^{(\mathrm{on})}-C_{RL}^{(\mathrm{off})},
\end{aligned}
\label{eq:pulse-nonstationary-correlation}
\end{equation}
where in each setting $\delta\sigma^z$ is measured relative to that setting's mean. The chain evolves under the chosen source protocol with the detectors uncoupled before the sensing windows. Expanding Eq.~\eqref{eq:detector-coupling} to second order in the detector couplings, the local contributions cancel in the difference of contrasts:
\begin{equation}
\begin{aligned}
\Delta\chi_+-\Delta\chi_-
={}&2\!\int\!dt\,dt'\,g_R(t)g_L(t')\\
&\times\Delta C_{RL}(t,t')+O(g_s^3).
\end{aligned}
\label{eq:pulse-filtered-signal}
\end{equation}
Thus tomography measures a controlled, time-filtered source-induced cross-correlation. The leading detector phases reflect the mean fields; accessing retarded chain response requires additional controls or analysis of other density-matrix elements. Equation~\eqref{eq:pulse-filtered-signal} concerns the contrast magnitudes and the symmetrized correlation.

For a simple explicit signal, let both windows be centered at the same time $T$, with $g_s(t)=\eta_s f_w(t-T)$. Here $\eta_s$ is the dimensionless pulse area, $f_w$ is a real normalized envelope of width $w$, and $\int dt\,f_w(t)=1$. If the window is narrow compared with the source-pulse width $\tau$ and travel time $L/v$, but broad compared with the microscopic cutoff time, the integral samples the equal-time spin correlation. Using Eq.~\eqref{eq:zz}, for $u=T-L/v$ we obtain
\begin{equation}
\frac{\Delta\chi_+-\Delta\chi_-}{2\eta_R\eta_L}
\simeq\Delta C_{RL}(T,T)
=-\frac{\mathcal A^2v^2}{16\pi^2L^2}\sin^2\theta(u).
\label{eq:pulse-short-window}
\end{equation}
Here $\mathcal A$ is the lattice-to-continuum coefficient defined before Eq.~\eqref{eq:zz}; the relation applies at separations and times within the continuum regime. For the linear ramp in Eq.~\eqref{eq:q1}, $\tan[\theta(u)/2]=(u-t_0)/\tau$, and the predicted contrast difference is
\begin{equation}
\displaystyle
\Delta\chi_+-\Delta\chi_-
\simeq-\frac{\eta_R\eta_L\mathcal A^2v^2}{2\pi^2L^2}
\frac{\tau^2(u-t_0)^2}{[(u-t_0)^2+\tau^2]^2}.
\label{eq:pulse-tomography-result}
\end{equation}
The source-dependent difference has two negative lobes centered at $T=t_0+L/v\pm\tau$, and its magnitude scales as $L^{-2}$ in this local-spin observable. It vanishes at $T=t_0+L/v$; the outgoing-mode cross signal need not vanish there because a local spin also contains an incoming field. These features provide a testable reference for source-on/source-off tomography, subject to finite-window corrections, weak-coupling errors, detector calibration, and the physical implementation of the ideal drive. Neither the cross-correlation nor Eq.~\eqref{eq:pulse-tomography-result} alone witnesses entanglement in the chain. The proposed capture of the pulse, the ensuing conditional chain state, and the detector Bell fidelity require the separate calculation described by Eq.~\eqref{eq:detector-conditional}.

\end{document}